\documentclass[aps,prapplied,reprint,amsmath,amssymb]{revtex4-2}
\usepackage{graphicx}

\usepackage{xspace}
\usepackage{xpunctuate}
\usepackage[colorlinks=true,allcolors=blue]{hyperref}
\DeclareRobustCommand\etal{\xperiodafter{\emph{et al}}}

\newcommand{\bvo}{BiVO$_4$\xspace}
\newcommand{\bzto}{Ba$_2$ZnTeO$_6$\xspace}
\newcommand{\qx}{Q_{x}\xspace}
\newcommand{\qy}{Q_{y}\xspace}
\newcommand{\Epk}{E_{\mathrm{pk}}\xspace}

\begin{document}

\title{Writing ferroelastic order with light} %
\author{Alaska Subedi}
\affiliation{CPHT, CNRS, \'Ecole polytechnique, Institut Polytechnique
  de Paris, 91120 Palaiseau, France}

\date{\today}

\begin{abstract}
I show that linearly polarized light can be used to write an arbitrary
variant of two- and three-state ferroelastic systems by changing only
the polarization angle of the pump pulse regardless of the initial
variant.  Since the electric field of light is odd under inversion and
the ferroelastic distortion even, they cannot couple linearly to each
other in centrosymmetric materials.  However, a linearly polarized
pump pulse driving an infrared mode can exert a directional force on
the ferroelastic distortion via a nonlinear coupling that is linear in
the ferroelastic and quadratic in the infrared phonon coordinates.
The direction of the time-averaged force due to this coupling can be
controlled by varying the polarization angle of the pump pulse.  My
calculations for the two-state BiVO$_4$ and three-state
Ba$_2$ZnTeO$_6$ show that the written variant persists after the
driven infrared vibration has decayed, irrespective of the starting
variant.  In Ba$_2$ZnTeO$_6$, I also find that changing only the pump
duration can cause exchange between two variants while the third
variant returns to its own well.  Writing retains information about
the polarization angle of the pump pulse, whereas exchange remembers
the initial variant.
\end{abstract}

\maketitle

\section{Introduction}

Ferroelastic order in a centrosymmetric structure is even under
inversion, whereas the electric field of light is odd.
Unlike a polar distortion, a ferroelastic distortion does
not couple linearly to light.
Therefore, it is difficult to excite a ferroelastic distortion using
light pulses.
Even more challenging is to write the desired ferroelastic variant
using the same light pulse regardless of the initial
variant.
When a material has more than two symmetry-equivalent variants, each
variant has multiple possible destinations for switching.
If one could write an arbitrary ferroelastic variant by changing the
polarization angle of a linearly polarized pump pulse, the crystal
would retain information about the polarization even though
ferroelastic order does not couple linearly to light.

Ferroelastic transitions are often driven by elastic
instabilities~\cite{schw96}, but some materials exhibit a ferroelastic
distortion primarily due to an unstable non-fully-symmetric Raman mode
at the Brillouin zone center~\cite{pinc79,bado22}.
Ionic Raman scattering~\cite{wall71,mart74} can be used to excite
these Raman modes indirectly by pumping an infrared mode with light.
A coupling linear in the Raman and quadratic in the infrared
coordinates allows such excitation, and this type of cubic coupling is
possible when the infrared mode is degenerate~\cite{fors11}.
The nonlinear phonon coupling can result in a nonzero time-averaged
force when the infrared mode is driven~\cite{sube21}.
Coherent oscillations at a frequency corresponding to an $E_g$ mode
after a midinfrared pump have been observed in metallic
La$_{0.7}$Sr$_{0.3}$MnO$_3$, which F\"orst \etal~\cite{fors11,fors13}
attributed to such a cubic coupling with a doubly degenerate $E_u$
mode.
When the infrared mode is nondegenerate, the cubic coupling with a
non-fully-symmetric Raman mode is not allowed because the square of
every nondegenerate mode is fully symmetric~\cite{sube14}.
However, two nondegenerate infrared modes with different irreducible
representations (irreps) can couple to such a Raman mode at cubic
order.
Calculations on ErFeO$_3$ by Juraschek \etal~\cite{jura17} found that
the transient force on the $B_{1g}$ mode due to the coupling reverses
when
the polarization of the pump is rotated by 90$^\circ$, although the
Raman coordinate oscillates across its equilibrium position.
Importantly, Radaelli showed that the direction of the rectified force
in the two-dimensional $E_{g}$ space can be continuously controlled by
varying the polarization angle of the pump on a doubly degenerate
$E_u$ infrared mode~\cite{rada18}.

There have been reports of coherent excitation of an $E_g$ mode after
a pump on an $E_u$ mode in LaAlO$_3$~\cite{hort20,neug21} and
Bi$_2$Se$_3$~\cite{mina26} and of polarization-dependent phase
reversal of a $B_{3g}$ mode after a pump on $B_{1u}$ and $B_{2u}$
modes in TbFeO$_3$~\cite{kova26}.
In PbWO$_4$, Yamamoto \etal~\cite{yama26} found evidence that a $B_g$
mode transiently rectifies after a narrowband pump on an $E_u$ mode,
whereas the oscillations of the $B_g$ mode cross zero for a broadband
pump.
In these studies, the cubic coupling acts on dynamically stable
Raman modes.
If the Raman modes were unstable, they would produce energy minima
that are related by rotational symmetry.
The rectified force would change the relative energies of these
minima, and this could be used to write a particular variant by
changing the polarization axis of the pump pulse.

\begin{figure*}[!ht]
  \centering
  \includegraphics[width=\textwidth]{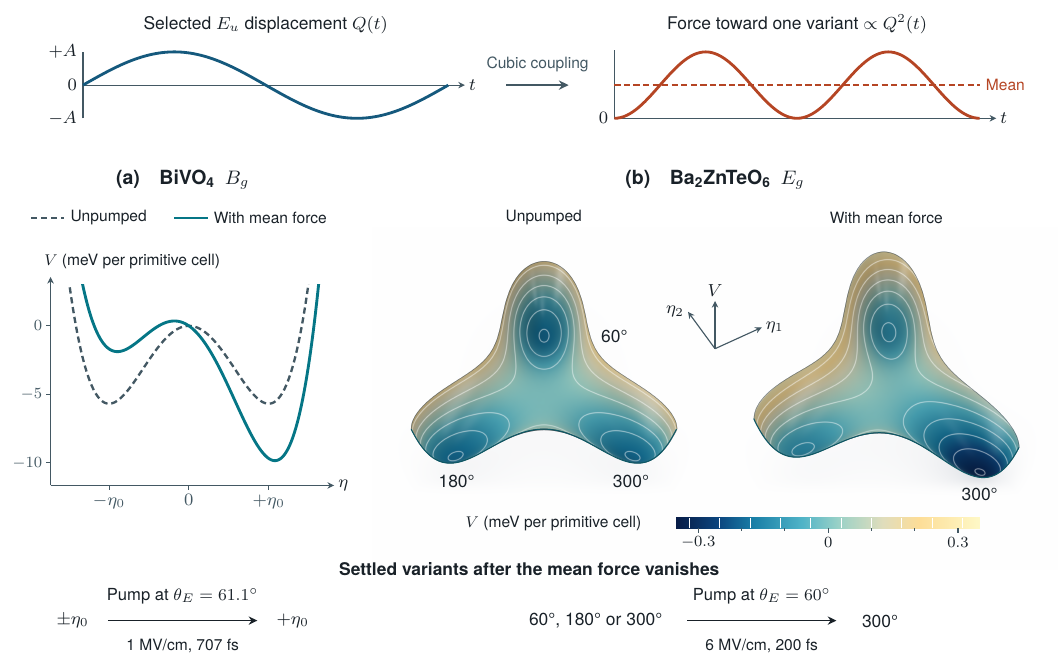}
  \caption{Writing a ferroelastic variant in the fixed-cell models of
    (a) \bvo with the equilibrium distortion set by the 295~K
    structure and (b) \bzto with a softened three-well potential.
    The top row shows that the force derived from the cubic coupling
    toward a ferroelastic variant due to $E_u$ motion $Q(t)$ is
    proportional to $Q^2(t)$.
    The middle row shows the unpumped
    $V_0=V(\boldsymbol{\eta},\mathbf{0})$ and the tilted
    $V_0+\overline{V}^{(3)}$ potential energies for the two materials.
    The time-averaged cubic coupling energy is given by
    Eq.~\ref{eq:coupling-energies}.  The amplitude $A$ and
    polarization angle $\theta$ of the $E_u$ motion used for the
    illustration are (a) $A = 0.25$ U and $\theta = 61.1^\circ$ for
    \bvo and (b) $A=0.35$ U and $\theta = 60^\circ$ for \bzto.
    In the bottom row, the arrows connect the initial and settled
    variants obtained by solving Eq.~\ref{eq:equations-of-motion} for
    each starting variant.
    The peak internal field and intensity full width at half maximum
    are 1~MV/cm and 707~fs in (a) and 6~MV/cm and 200~fs in (b).  }
  \label{fig:writing}
\end{figure*}

Previous calculations have shown that linearly polarized light can
lift the degeneracy of ferroelastic variants through anisotropic
dielectric response~\cite{zhou18,pan20,zhou21}.
In tetragonal BaTiO$_3$, ferroelastic strain, a secondary order
parameter, has been observed to reorient when ferroelectric
polarization is switched by 90$^\circ$ using infrared
pulses~\cite{kwaa24,kwaa26}.
He and Khalsa theoretically predicted that the helicity of circularly
polarized light can be used to write a particular ferroaxial variant
in RbFe(MoO$_4$)$_2$ regardless of the initial variant~\cite{he24}.
Zeng \etal have observed reversible, nonvolatile switching of the
ferroaxial order in this material using circularly polarized
midinfrared pulses, while the measurements leave unanswered whether
writing occurs~\cite{zeng25}.
The aforementioned studies raise a related question.
In materials where ferroelastic order derives from an unstable Raman
mode, can linearly polarized light be used to write any available
ferroelastic variant?

I show that ferroelastic order can be written in both two- and
three-state systems by driving their high-frequency infrared phonon
modes using linearly polarized light pulses.
I illustrate this method in \bvo and \bzto, which have two and three
ferroelastic variants related by fourfold and threefold rotations,
respectively.
The ferroelastic order parameters are $B_{g}$ and $E_g$ phonon
coordinates of the parent phases.
I used density functional theory to obtain the energy surfaces as
functions of the ferroelastic and high-frequency $E_u$ phonon
coordinates while keeping the lattice vectors fixed.
In \bvo, the quadratic coefficient of the $B_g$ coordinate was
modified to
introduce a double well that
reproduces the amplitude of the ferroelastic distortion at
295~K~\cite{slei79}.
In \bzto, the quadratic coefficient of the $E_g$ coordinate was
modified to make the existing energy wells shallower, representing the
conditions expected $\sim$40~K below the transition temperature.
I solved the coupled equations of motion for the ferroelastic and
infrared coordinates starting from every variant.
I find that any desired variant can be written in either material by
changing only the polarization angle of the pump pulse.
In \bzto, I also find that changing the pulse duration alone can make
two variants settle in each other's wells while the third variant
remains in its original well.

\section{Coupling of infrared phonons to the ferroelastic distortion}

The ferroelastic transitions in \bvo~\cite{pinc79} and
\bzto~\cite{more18,bado22} have been attributed to Raman-active phonon
instabilities at the Brillouin zone center.
So I keep the lattice vectors fixed in both materials and use the
phonon-derived internal distortions as the ferroelastic order
parameters.
Fig.~\ref{fig:writing} illustrates the writing process in the two
materials.
The top row shows that both signs of the infrared displacement produce
a force in the same direction because of the quadratic dependence on
the infrared coordinate.
The middle row shows the calculated unpumped and time-averaged
potential energies for the two materials.
The energies are given as a
function of the $B_g$ mode coordinate $\eta$ in \bvo and the $E_g$
mode coordinates $\eta_1$ and $\eta_2$ in \bzto.
There are two equivalent minima at opposite values of $\eta$ in \bvo,
while \bzto has three symmetry-equivalent minima 120$^\circ$ apart in
the $(\eta_1, \eta_2)$ plane.
The pump-induced infrared vibration transiently changes the relative
energies of the minima, favoring the positive variant in \bvo and
the 300$^\circ$ variant in \bzto.
But the minima are again equal in energy after the materials come back
to equilibrium.
The bottom row shows the final positions of the ferroelastic variants
that occupied different wells before the pump pulse.
Both starting variants in \bvo settle in the positive well for the
pulse polarized at 61.1$^\circ$.
In \bzto, all three starting variants settle in the well at
300$^\circ$ for the pulse polarized at 60$^\circ$.

A force favoring one of the symmetry-equivalent minima can arise from
a term in the energy that is linear in the ferroelastic order
parameter and quadratic in the $E_u$ mode coordinates $\qx$ and $\qy$.
Since the energy is a scalar, the quadratic combination of the $E_u$
mode coordinates must transform like the ferroelastic order parameter.
The symmetric part of $E_u \otimes E_u$ decomposes into $A_g \oplus
2B_g$ in the parent point group $4/m$ of \bvo and $A_{1g} \oplus E_g$
in $\bar{3}m$ of \bzto.  So this cubic coupling is allowed by
symmetry.
From the character tables, the anisotropic combinations $\qx^2 -
\qy^2$ and $2\qx\qy$ each have $B_{g}$ symmetry in \bvo and together
form a basis for the $E_{g}$ irrep in \bzto.
On the other hand, the isotropic
combination $\qx^2 + \qy^2$ is fully symmetric and independent of the
axis of motion.
Therefore, it cannot couple linearly to the ferroelastic order
parameter.
The rectified force on the ferroelastic coordinate due to the cubic
coupling depends linearly on the time averages of the two anisotropic
combinations.
The linear $E_u$ motion at an angle $\theta$ measured from the $x$
axis can be described by $(\qx(t),\qy(t)) = A\cos(\Omega t)
(\cos\theta,\sin\theta)$, where $A$ is the peak phonon amplitude and
$\Omega$ is the angular frequency.
The averages of the two anisotropic combinations over the $E_u$
oscillations then form the ordered pair
\begin{equation}
  \begin{aligned}
    \mathbf{S} &= (S_1, S_2) %
    = \bigl(\langle \qx^2 - \qy^2
    \rangle,\,\langle 2\qx\qy \rangle\bigr) \\ &=
    A^2\langle\cos^2(\Omega t)\rangle
    \bigl(\cos^2\theta-\sin^2\theta,\,2\cos\theta\sin\theta\bigr)
    \\ &= \frac{A^2}{2}\bigl(\cos 2\theta,\,\sin 2\theta\bigr).
  \end{aligned}
  \label{eq:quadratic-average}
\end{equation}

The time-averaged cubic coupling energy between the ferroelastic
order parameter and the driven $E_u$ mode is given by
\begin{equation}
  \begin{aligned}
    \overline{V}^{(3)}_{\mathrm{BiVO_4}}
    &= \eta(g_1 S_1 + g_2 S_2) \\
    &= \frac{\eta
      A^2}{2}\bigl[g_1\cos(2\theta)+g_2\sin(2\theta)\bigr], \\
    \overline{V}^{(3)}_{\mathrm{Ba_2ZnTeO_6}}
    &= g\,\boldsymbol{\eta}\cdot\mathbf{S}
    = g(\eta_1 S_1 + \eta_2 S_2) \\
    &= \frac{g A^2 \rho}{2}\cos(\phi - 2\theta).
  \end{aligned}
  \label{eq:coupling-energies}
\end{equation}
Here, $g_1$ and $g_2$ are the coupling coefficients in \bvo and $g$ is
the one in \bzto.  There are two independent coefficients in \bvo
because the $B_g$ irrep occurs twice in the symmetric part of $E_u
\otimes E_u$.  In \bzto, $E_g$ occurs only once.
The $E_g$ distortion coordinates $(\eta_1,\eta_2)$ are chosen such
that they transform under the parent symmetry operations in the same
way as the ordered pair $(\qx^2-\qy^2, 2\qx\qy)$.
I have also introduced the polar representation $(\eta_1,\eta_2) =
\rho(\cos\phi,\sin\phi)$, where $\rho$ is the amplitude of the $E_{g}$
distortion and $\phi$ its angle from the positive $\eta_1$ axis.
As one can see, the coupling energies in
Eq.~\ref{eq:coupling-energies} depend on $2\theta$.
So rotating the axis of the $E_u$ oscillations by 90$^\circ$ reverses
the sign of the force on the ferroelastic coordinate due to the cubic
coupling in \bvo.
In \bzto, a 60$^\circ$ rotation of the $E_u$ axis turns the force on
the ferroelastic coordinates by 120$^\circ$.

To obtain the cubic coupling coefficients, I first calculated the
energy surfaces as functions of the ferroelastic and the
highest-frequency $E_u$ mode coordinates of the respective parent
phases using density functional theory.
I then fitted the calculated energy surfaces to polynomials containing
symmetry-allowed terms up to sixth order in \bvo and tenth order in
\bzto.
For \bvo, I obtain $g_1 = 29.52$ and $g_2 = -46.89$~meV/U$^3$ per
primitive cell, where U = \AA$\sqrt{\textrm{amu}}$.
At fixed $E_u$ amplitude, $\theta = 61.1^\circ$ makes $(S_1, S_2)$
antiparallel to $(g_1, g_2)$ and thus maximizes the force from the
cubic coupling toward positive $\eta$.
So the coupling lowers the energy of the positive variant and raises
that of the negative one.
For \bzto, I obtain $g=2.75$~meV/U$^3$ per primitive cell.
For $\theta = 60^\circ$, $(S_1, S_2)$ points in the 120$^\circ$
direction.
It is antiparallel to the distortion of the 300$^\circ$ variant and
makes an angle of 60$^\circ$ with the distortions of the 60$^\circ$
and 180$^\circ$ variants.
Since $g>0$, the coupling then lowers the energy of the 300$^\circ$
variant and raises those of the other two variants equally.

In Eq.~\ref{eq:coupling-energies}, $\theta$ specifies the axis along
which the $E_u$ mode oscillates.
When this mode is externally driven, it experiences a driving force
along the polarization direction of the pump pulse.
However, the restoring force on the $E_u$ mode can have a component
perpendicular to the pump polarization due to nonlinear coupling with
the ferroelastic distortion.
In the dynamical calculations, I choose the polarization angle
$\theta_E$ of the electric field and obtain $\qx(t)$ and $\qy(t)$ from
the coupled equations of motion.
Since the pump pulse has a finite duration, the driven $E_u$ vibration
decays due to damping, and the pump-induced energy differences between
the variants also vanish.
So a temporary lowering of the energy of one variant does not
necessarily imply that all starting variants will settle in the
corresponding well after the pump pulse.

To determine the final destinations of the starting variants, I
calculate the pump-induced trajectories by solving the equations of
motion for the infrared coordinates $\mathbf{Q} = (\qx,\qy)$ and
ferroelastic coordinates $\boldsymbol{\eta}$
\begin{equation}
  \begin{aligned}
    \ddot{\mathbf{Q}} + \Gamma_Q\dot{\mathbf{Q}}
    &= -\nabla_{\mathbf{Q}} V + Z\,\mathbf{E}(t), \\
    \ddot{\boldsymbol{\eta}}
    + \Gamma_\eta\dot{\boldsymbol{\eta}}
    &= -\nabla_{\boldsymbol{\eta}} V.
  \end{aligned}
  \label{eq:equations-of-motion}
\end{equation}
The second line corresponds to scalar $\eta$ in \bvo and to
$(\eta_1,\eta_2)$ in \bzto.
Here, $V$ is the potential energy of the model as a function of the
infrared and ferroelastic coordinates, including the higher-order
terms used in the fit.
$\Gamma_Q$ and $\Gamma_\eta$ are the damping rates.
The eigenvectors corresponding to $\qx$ and $\qy$ are chosen such that
their mode effective charge vectors point along the positive $x$ and
$y$ axes, respectively.
For a doubly degenerate $E_u$ mode, symmetry requires that the two
charge vectors have the same magnitude $Z$, which relates the electric
field $\mathbf{E}(t)$ of the pump pulse to the driving force on the
infrared mode.
I use $\mathbf{E}(t) = E_{\mathrm{pk}}\,e^{-2\ln 2\,(t/\tau_I)^2}
\cos(\omega_{p} t) \bigl(\cos\theta_E,\sin\theta_E\bigr)$,
where $E_{\mathrm{pk}}$ is the peak internal field,
$\omega_{p}$ is the angular frequency of the pulse,
$\theta_E$ is measured from the crystal $x$ axis, $\tau_{I}$ is the
full width at half maximum of the intensity envelope, and $t = 0$ is
the pulse center.

Before the pump pulse arrives, the lattice is at a minimum of the
unpumped potential energy $V$, with the infrared coordinates
$\qx=\qy=0$ and all mode velocities set to zero.
For each set of pump parameters, I solve
Eq.~\ref{eq:equations-of-motion} for every starting ferroelastic
variant.
After the pump pulse decays and the electric field becomes negligible,
the infrared and ferroelastic coordinates continue to evolve from the
positions and velocities they have reached.
Because of damping, the infrared coordinate decays to its equilibrium
position $\mathbf{Q}=\mathbf{0}$, while the ferroelastic coordinate settles in
one of the unpumped minima.
I then compare the final destinations of all the starting variants,
including the one initially in the target well, to ascertain if
writing has occurred.

\section{Writing either ferroelastic variant in \(\mathrm{BiVO_4}\)}

I find that all five zone-center $B_{g}$ modes of tetragonal \bvo are
stable in calculations using the PBEsol functional, in agreement with
previous studies~\cite{pell18,liu22}.
I mapped the measured 295 K monoclinic structure~\cite{slei79} into
the relaxed tetragonal cell to remove the homogeneous strain and
projected the mass-weighted atomic displacements onto the eigenvectors
of the five $B_{g}$ modes.
I find that the lowest-frequency mode accounts for 92.4\% of the
squared mass-weighted $B_{g}$ distortion.
Therefore, I use the coordinate of this mode as the ferroelastic order
parameter $\eta$.  The projection gives $\eta_0 = 2.307$ U, with the
convention that the positive direction of $\eta$ is toward the
measured variant.
To model the ferroelastic instability, I set the minima of the
potential energy $V(\eta,\mathbf{0})$ at $\pm\eta_0$ by changing only
the coefficient of $\eta^2$ in the sixth-order fit.
The resulting unpumped barrier $V(0,\mathbf{0}) -
V(\eta_0,\mathbf{0})$ is 5.681 meV per 12-atom primitive cell.

\begin{figure*}[!t]
  \centering
  \includegraphics[width=\textwidth]{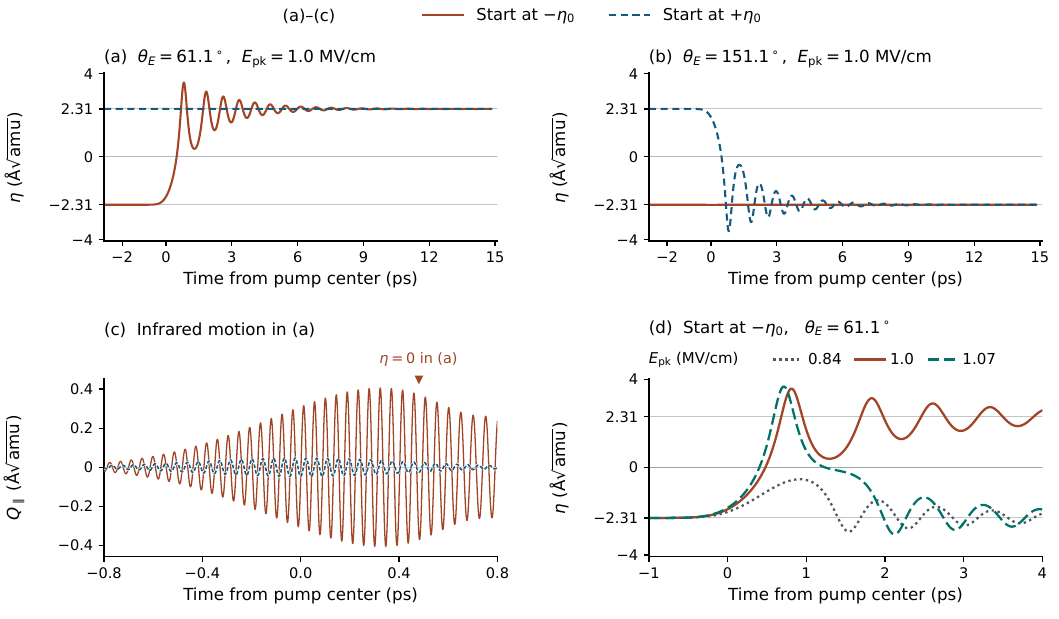}
  \caption{Calculated dynamics of the ferroelastic and infrared
    coordinates in the fixed-cell model of \bvo.  These were obtained
    using pump pulses with intensity FWHM $\tau_I =
    707$ fs and frequency $\omega_p/2\pi = 22.86$ THz.
    Time evolution of the $B_g$ ferroelastic coordinate
    $\eta$ at a peak internal field $E_{\textrm{pk}} = 1.0$ MV/cm for
    pump polarization angles $\theta_E$ of (a) 61.1$^\circ$ and (b)
    151.1$^\circ$ measured from the crystal $x$ axis.  After the
    pulse, both starting variants $\pm\eta_0$ settle in the positive
    well in (a) and in the negative well in (b).
    These results show that either variant can be written
    independently of the starting variant.
    (c) The component $Q_{\parallel}$ of the infrared coordinate
    $\mathbf{Q}$ along the pump polarization for the two trajectories
    in (a).  A shorter time interval is shown to resolve the
    oscillations.  Even before $\eta$ crosses zero (triangle), their
    amplitude is much larger for the $-\eta_0$ starting variant than
    for the $+\eta_0$ starting variant.
    (d) Early-time evolution of $\eta$ for the $-\eta_0$ starting
    variant at $\theta_E = 61.1^\circ$. The solid curve is the same as
    in (a).  At 0.84 MV/cm, $\eta$ turns back before reaching zero,
    whereas it crosses zero twice at 1.07 MV/cm.
  }
  \label{fig:bvo-trajectories}
\end{figure*}

Figs.~\ref{fig:bvo-trajectories}(a) and (b) show the trajectories of
the ferroelastic coordinate $\eta$ for a peak internal field
$E_{\mathrm{pk}} = 1.0$~MV/cm at pump polarization angles $\theta_E =
61.1^\circ$ and 151.1$^\circ$, respectively.  For each value of
$\theta_E$, I used the same pump pulse to drive the highest-frequency
$E_u$ mode coordinates $(\qx,\qy)$ in both starting variants ($\eta=\pm\eta_0$).
The pulse used in this example had an intensity FWHM $\tau_I = 707$ fs
and a frequency $\omega_p/2\pi = 22.86$ THz.
The ferroelastic distortion splits the $E_u$ doublet, and the pump
pulse is nearly resonant with the higher-frequency mode.
The calculated mode effective charge of the $E_u$ mode is $Z = 2.35$
$e/\sqrt{\mathrm{amu}}$.
I also used the damping rates $\Gamma_Q = 2.0$ and $\Gamma_{\eta}
= 1.0$ ps$^{-1}$.

For $\theta_E = 61.1^\circ$, the trajectory starting at $-\eta_0$
crosses $\eta = 0$ about 0.48 ps after the center of the pump pulse
[Fig.~\ref{fig:bvo-trajectories}(a)].
It then overshoots $+\eta_0$ and oscillates about this value even
after the pump field has become negligible.
Finally, it settles in the positive well when its oscillations decay.
Meanwhile, the variant starting in the positive well at $\eta_0$
barely moves due to the pump pulse.
Its largest displacement is 0.25\% of the equilibrium distortion and
is not discernible in Fig.~\ref{fig:bvo-trajectories}(a).
Hence, the pump pulse with $\theta_E = 61.1^\circ$ causes both
starting variants to settle in the positive well.
As is evident from Fig.~\ref{fig:bvo-trajectories}(b), rotating the
polarization angle of the pump pulse by 90$^\circ$ to $\theta_E =
151.1^\circ$ interchanges the roles of the two starting variants.
The variant starting at $-\eta_0$ barely moves, while the one starting
at $+\eta_0$ settles in the negative well.
For each polarization, I obtain the same final variant at all the ten
peak internal fields studied from 0.85 to 1.06 MV/cm.
Thus, in the fixed-cell model of \bvo, either ferroelastic variant can
be written by choosing the polarization of the pump pulse.

It is intriguing to note that the same pump pulse switches one variant
but barely moves the other.
This suggests that the two starting variants experience rectified
forces of different magnitudes.
Since the force due to the cubic coupling is quadratic in $\qx$ and
$\qy$, the amplitude of the infrared oscillations could be different
for the two variants.
Fig.~\ref{fig:bvo-trajectories}(c) shows the component $Q_{\parallel}$
of $\mathbf{Q}$ along the pump polarization for the two trajectories
in Fig.~\ref{fig:bvo-trajectories}(a).
Indeed, I find that the peak $|\mathbf{Q}|$ is 0.41 U for the
$-\eta_0$ starting variant, while it is 0.05 U for the $+\eta_0$
starting variant.

Such a difference occurs because the same cubic
coupling that produces the rectified force also modifies the infrared
restoring force.
The cubic coupling term in $V$ contributes
$2\eta[g_1\cos(2\theta)+g_2\sin(2\theta)]$ to the infrared force
constant for motion along $\theta$.
For $\theta=61.1^\circ$, this
term increases the force constant at $\eta = -\eta_0$ and decreases it
at $\eta = +\eta_0$.
In the potential used for the dynamics, the $E_u$ doublet has a
frequency of 21.21 THz at $\eta=0$ and splits into two modes with
frequencies of 19.95 and 22.86 THz at both minima.
At $\eta=-\eta_0$, the higher-frequency mode is polarized along
the direction $\theta=61.17^\circ$, while the lower-frequency mode
is polarized along the perpendicular direction $\theta=151.17^\circ$.
The polarizations of the two modes are interchanged at
$\eta=+\eta_0$.
For $\theta_E = 61.1^\circ$, the mode polarized nearly along the
pump field is close to resonance at $\eta=-\eta_0$ but far from
resonance at $\eta=+\eta_0$.
So the pump pulse drives large-amplitude oscillations of the
higher-frequency mode for the $-\eta_0$ starting variant.
For the $+\eta_0$ starting variant, the amplitude of the infrared
oscillations remains small.
The resulting rectified force on the ferroelastic coordinate is weak,
and this variant barely moves.

For each polarization, I varied the peak internal field
$E_{\mathrm{pk}}$ from 0.80 to 1.40 MV/cm while keeping the other pump
parameters fixed.
At $\theta_E = 61.1^\circ$, the variant starting at $+\eta_0$ barely
moves at any of the fields studied.
On the other hand, the variant
starting at $-\eta_0$ shows a noticeable displacement toward $\eta =
0$ even at 0.80 MV/cm.
At 0.84 MV/cm, $\eta$ turns back before reaching zero
[Fig.~\ref{fig:bvo-trajectories}(d)].
For $E_{\mathrm{pk}} = 1.0$ MV/cm,  $\eta$ crosses zero and
overshoots $+\eta_0$ before settling in the positive well.
At 1.07 MV/cm, $\eta$ also overshoots but then swings back past
$-\eta_0$ and settles in the negative well.
For both pump polarizations, I find that each variant settles in its
initial well at all fields studied outside the 0.85--1.06 MV/cm range.

\section{Writing any of the three ferroelastic variants in \(\mathrm{Ba_2ZnTeO_6}\)}

\begin{figure*}[!t]
  \centering
  \includegraphics[width=\textwidth]{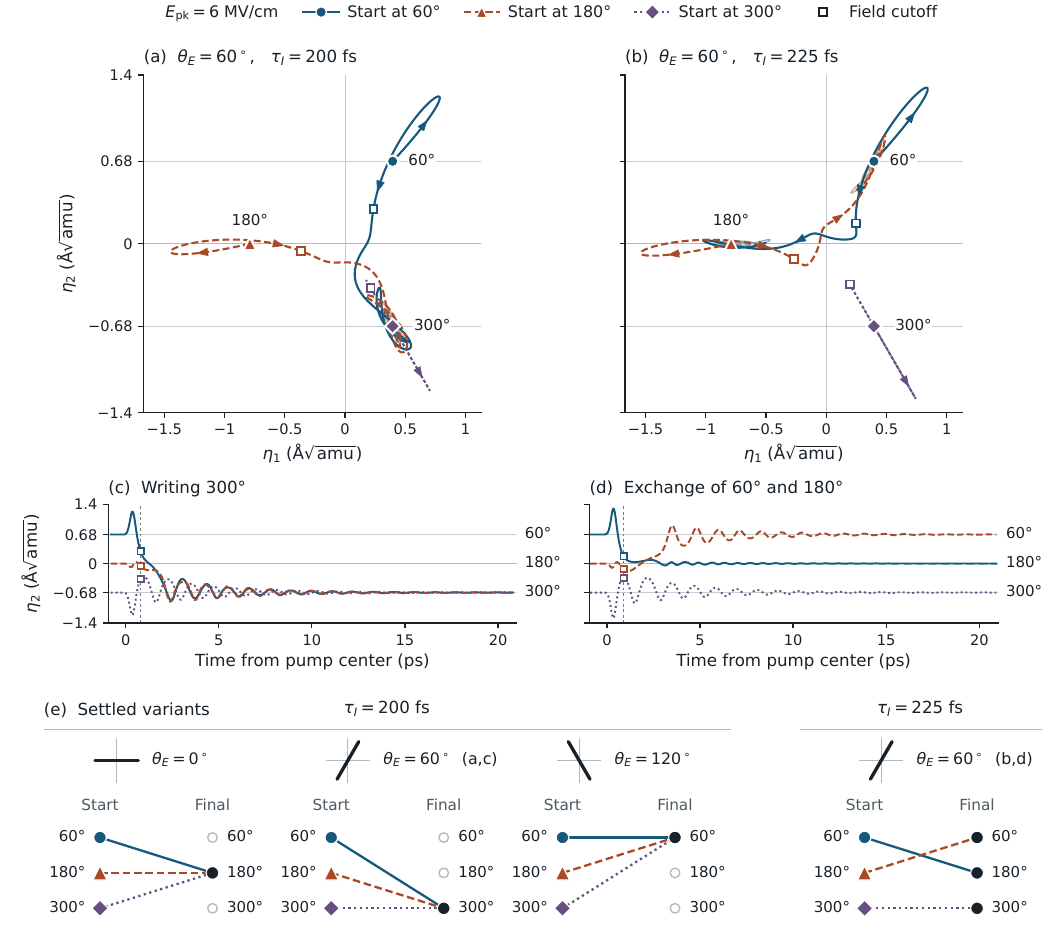}
  \caption{Calculated dynamics of the ferroelastic coordinates in the
    softened fixed-cell model of \bzto.  These were obtained using
    pump pulses with peak internal field $\Epk = 6$~MV/cm and
    frequency $\omega_p/2\pi = 19.07$~THz.
    Trajectories of the $E_g$ ferroelastic coordinates
    $(\eta_1,\eta_2)$ of the three starting variants for pump
    polarization $\theta_E = 60^\circ$ and intensity FWHM $\tau_I$ of
    (a) 200 fs and (b) 225 fs.
    (c) and (d) Time evolution of $\eta_2$ for the trajectories in
    panels (a) and (b), respectively.
    Open squares indicate the beginning of the field-free evolution
    of the trajectories.
    The three starting variants settle in the 300$^\circ$ well for
    $\tau_I = 200$~fs, whereas the 60$^\circ$ and 180$^\circ$ variants
    settle in each other's wells and the 300$^\circ$ variant remains
    in its original well for $\tau_I = 225$~fs.
    (e) The starting variants denoted by filled symbols of different
    shapes are connected by lines to their final destinations denoted
    by black dots.
    All three lines converge on a single black dot in each of the
    first three diagrams.
    Therefore, writing occurs for $\tau_I = 200$~fs and the written
    variant can be selected by changing $\theta_E$.
    The last diagram shows that exchange occurs for $\tau_I = 225$~fs.
  }
  \label{fig:bzto-trajectories}
\end{figure*}

\bzto exhibits a first-order ferroelastic transition from the trigonal
$R\overline{3}m$ phase to the monoclinic $C2/m$ phase~\cite{gibb16}
around 140--150~K~\cite{more18,bado22}.
According to first-principles phonon calculations~\cite{bado22,zine22},
condensation of an unstable doubly degenerate $E_{g}$ phonon mode at
the Brillouin zone center is responsible for this transition.
I reproduced this instability and used the calculated phonon
eigenvectors to map the $E_g$ energy surface.
I find that the three symmetry-equivalent minima at $\phi =$ 60$^\circ$,
180$^\circ$, and 300$^\circ$ lie 21.68 meV per primitive cell
below the saddle points.
Raman experiments in the low-temperature phase show that both the
$E_g$-derived modes soften on warming~\cite{more18,bado22}, which
suggests that the ferroelastic wells become shallower as the
transition is approached from below.
Zeng \etal~\cite{zeng25} recently observed reversible switching of the
ferroaxial order in RbFe(MoO$_4$)$_2$ using circularly polarized light
at 180~K, which is near the structural phase transition temperature of
approximately 190~K~\cite{klim03,wask10}.
But they observed no switching at 170~K up to a pump fluence
of approximately 20 mJ/cm$^2$~\cite{zeng25}.

In the parent $R\overline{3}m$ phase of \bzto, symmetry arguments show
that the leading anisotropy of the $E_g$ energy surface varies as
$\rho^3\cos(3\phi)$.
On the other hand, Eq.~\ref{eq:coupling-energies} shows that the
time-averaged directional coupling is proportional to $\rho$ at fixed
infrared amplitude.
Therefore, the anisotropy decreases much faster than the directional
coupling as the equilibrium distortion decreases.
To study switching in the shallower potential expected on warming, I
change only the coefficient of $\rho^2$ in the potential energy
$V(\rho,\phi,\mathbf{0})$ from $-10.04$ to $-0.10$ meV/U$^2$ per
primitive cell.
Using a simple Landau model, I estimate that the latter value
corresponds to a temperature about 40 K below the ferroelastic
transition \mbox{(see Appendix~\ref{app:fits})}.
The small negative value leaves the $E_g$ mode of the parent structure
weakly unstable while preserving the three equivalent minima.
The equilibrium distortion $\rho_0$ decreases from 2.43 to 0.79 U and
the interwell saddle height from 21.68 to 0.19 meV per primitive cell.

Fig.~\ref{fig:bzto-trajectories}(a) shows the trajectories of the
ferroelastic coordinates $(\eta_1, \eta_2)$ for a peak internal field
$\Epk = 6$~MV/cm at pump polarization angle $\theta_E = 60^\circ$,
and Fig.~\ref{fig:bzto-trajectories}(c) shows the component
$\eta_2(t)$.
For all three starting variants, I drove the highest-frequency
$E_u$ mode coordinates $(\qx,\qy)$ with the same pulse of
intensity FWHM $\tau_I = 200$~fs and frequency 19.07~THz.
This pulse is nearly resonant with both components of the $E_u$
doublet, which splits into two modes with frequencies 19.02 and
19.05~THz due to the ferroelastic distortion.
The calculated mode effective charge of the $E_u$ mode is
$0.88$~$e/\sqrt{\textrm{amu}}$.
I used the damping rates $\Gamma_{Q} = 2.5$ and $\Gamma_{\eta} =
0.5$~ps$^{-1}$.

When the pump pulse arrives, the trajectories starting at $\phi =
60^\circ$ and $180^\circ$ make a large excursion away from the origin
$\boldsymbol{\eta} =(0,0)$ before turning toward it.
As they pass near the origin, the 60$^\circ$ trajectory turns
clockwise, whereas the 180$^\circ$ one turns counterclockwise.
Their paths are approximately mirror images about the axis of the
300$^\circ$ well.
The two starting variants are still in their original angular sectors
when the pulse field becomes negligible.
But they continue traveling toward the 300$^\circ$ well even after the
pulse and cross into this angular sector.
Both trajectories approach the origin, reaching a minimum amplitude of
0.154~U, yet neither passes through it, in contrast to the paths that
cross zero in \bvo.
They settle into the local minimum of the 300$^\circ$ well by
oscillating predominantly along the radial direction with decaying
amplitude.
The variant starting at 300$^\circ$ also makes an initial
displacement comparable to that of the other two variants.
It oscillates along the radial direction, retaining essentially the
same angle throughout the motion, while $\rho$ varies between 0.352
and 1.405~U.
It returns to its initial position as the amplitude of its
oscillations decays.

The variant starting in the target well oscillates with a large
amplitude in \bzto, whereas it barely moves in \bvo.
I find that the amplitudes of the infrared oscillations in \bzto are
comparable for all three starting variants, with peak $|\mathbf{Q}| =
0.4732\text{--}0.4735$ U.
This happens because the frequency splitting of the $E_u$
doublet due to the ferroelastic distortion is weak ($\sim0.025$~THz) in
\bzto, and both components remain close to resonance with the pump
irrespective of the starting variant.
In \bvo, the amplitude of the infrared oscillations is small for the
variant starting in the target well.
As discussed above, this is due to the large frequency splitting
($\sim2.91$ THz) of the $E_u$ doublet that causes the component
polarized nearly along the pump field to be far from resonance for this
variant.

Interestingly, all three variants initially move away from the origin
in \bzto [see Fig.~\ref{fig:bzto-trajectories}(a)].
The coefficient $u$ of the quartic coupling $V^{(4)}_{\mathrm{iso}} =
u \rho^2 |\mathbf{Q}|^2$ is $-12.07$~meV/U$^4$ per primitive cell.
The corresponding radial force $-\partial V^{(4)}_{\mathrm{iso}} /
\partial \rho = -2 u \rho |\mathbf{Q}|^2$ has no explicit angular
dependence.
Since $u < 0$, this force points away from the origin whenever the
infrared mode is excited.
At $\rho = \rho_0$, this force is almost seven times as large as the
maximum inward radial force $g|\mathbf{Q}|^2$ due to the cubic
coupling.

When the pump polarization angle $\theta_E$ is set to 0$^\circ$,
60$^\circ$, and 120$^\circ$ with all other pulse parameters unchanged,
the ferroelastic distortion settles at $\phi = 180^\circ$,
300$^\circ$, and 60$^\circ$, respectively, for all three starting
variants [see Fig.~\ref{fig:bzto-trajectories}(e)].
So rotating the pump polarization by 60$^\circ$ changes the
orientation of the written ferroelastic variant by 120$^\circ$.
This is consistent with the angular dependence $\cos(\phi-2\theta)$ of
the coupling energy in Eq.~\ref{eq:coupling-energies}.
Hence, any of the three variants can be written in the softened
fixed-cell model of \bzto by choosing the appropriate pump
polarization.

For $\theta_E = 60^\circ$ and $\tau_I = 200$~fs, I varied the peak
internal field $\Epk$ between 5.0 and 7.0~MV/cm in steps of 0.1~MV/cm.
I find that all seven sampled fields from 6.0 to 6.6~MV/cm write the
300$^\circ$ variant.
At the other fourteen fields, all three variants return to their
wells.
However, the trajectories differ below and above the writing range.
At $\Epk = 5.9$~MV/cm, the 60$^\circ$ and
180$^\circ$ variants approach the origin even more closely (0.118~U)
than at 6.0~MV/cm (0.154~U), but turn back before entering the angular
sector of the 300$^\circ$ well.
At $\Epk = 6.7$~MV/cm, these
two variants enter the 300$^\circ$ well and pass within 0.009 U of its
minimum.
But they subsequently swing back and settle in their original wells.
This closely parallels the behavior in \bvo below, within, and above
the writing range.

I also find that two variants can settle in each other's
wells while the third variant returns to its own well.
This occurs, for example, when the pulse duration $\tau_I$ is
increased to 225~fs with $\Epk = 6$~MV/cm and $\theta_E =
60^\circ$ unchanged.
The trajectories of the 60$^\circ$ and 180$^\circ$ variants swing away
from the origin and turn back toward it from different directions
[Fig.~\ref{fig:bzto-trajectories}(b)].
As in the case of the 200~fs pulse, the two variants are still in
their original angular sectors when the pulse field becomes
negligible.
However, the trajectories now cross into each other's angular sector
instead of the $300^\circ$ sector.
They then settle in the respective minima with decaying amplitude [see
  Fig.~\ref{fig:bzto-trajectories}(d)].
The variant initially at 300$^\circ$ again oscillates along the radial
direction and settles in its original well.
The last diagram in Fig.~\ref{fig:bzto-trajectories}(e) shows that the
final destinations of the three variants depend on their starting
well.
Hence, the $\tau_I = 225$~fs pulse fails to write a ferroelastic
variant.
The change from writing to exchange shows that the directional
preference due to the leading cubic coupling given by
Eq.~\ref{eq:coupling-energies} alone is insufficient to predict the
final destination.
Where the distortion settles depends on the positions and velocities acquired
during the pulse and on the subsequent damped dynamics according to the
equations of motion.

\section{Summary and conclusions}

In summary, I have shown that cubic coupling between ferroelastic
Raman and doubly degenerate infrared modes can be used to write an
arbitrary ferroelastic variant of a material by changing only the
polarization angle of the pump pulse.
I illustrated this writing mechanism in \bvo and \bzto, which have two
and three ferroelastic variants related by fourfold and threefold
rotations, respectively.
Thus, ferroelastic crystals can retain information about the
polarization angle of the pump pulse even after the pump-induced
vibration has decayed and the wells have regained their equal
energies.
In \bzto, I also find that changing only the pulse duration can trigger
exchange between two variants while the third variant remains in its
original well.
In contrast to writing, exchange retains information about the initial
ferroelastic variant because there is a one-to-one correspondence
between the initial and final variants.
Pump-induced ferroelastic writing could be experimentally verified by
preparing the crystal with different initial variant populations,
applying the same pump pulse to each preparation, and measuring the
final variant populations.
If writing can be demonstrated, it would enable optical recording of
information in both binary and ternary memory devices.

\begin{acknowledgments}
This project was provided with high-performance computing and storage
resources by GENCI at TGCC thanks to the grants 2025-A0190913028 and
2026-A0210913028 on the ROME partition of the supercomputer
Joliot-Curie.
\end{acknowledgments}

\section*{AI Use Disclosure}
The density functional and dynamics calculations presented here were
done by prompting GPT versions 5.5, 5.6 Sol, 6 Astra, 6.1 Sol, 6.2
Astra, and 6.3 Astra.  Around 500 turns were used for scientific
discussions, developing computational scripts, calculations, analysis,
preparing figures, and reviewing literature.  GPT 6.2 and 6.3 Astra
were used as editors during manuscript writing.  I directed the
calculations and checked whether the results were physically
reasonable.

\appendix

\section{Computational details}
The density functional calculations were performed using the {\sc
  quantum espresso} package version 7.5~\cite{gian09,gian17}.  This is
a pseudopotential-based planewave code.  All calculations were done
using the PBEsol exchange-correlation functional~\cite{perd08} and
scalar-relativistic ultrasoft pseudopotentials from {\sc pslibrary}
1.0.0~\cite{dalc14}.  The spin-orbit interaction was omitted.
Calculations for both \bvo and \bzto use primitive cells containing
two formula units.  A wave-function cutoff of 60 Ry and unshifted
$k$-point $6\times6\times6$ mesh were used for both compounds.
Charge-density cutoff was 800 Ry for \bvo and 600 Ry for \bzto.  The
electronic thresholds for convergence in energy-surface calculations
were 10$^{-10}$ Ry for \bvo and 10$^{-12}$ Ry for \bzto, and fixed
occupations were used throughout.  For \bvo, I started from the
experimental tetragonal $I4_1/a$ structure~\cite{slei79} and relaxed
both the lattice parameters and internal coordinates at zero external
pressure.  The calculated lattice parameters are $a = 5.1046$ and $c =
11.5375$ \AA. For \bzto, I used the experimental $R\overline{3}m$
lattice parameters at room temperature~\cite{bado22} with $a = 5.8236$
and $c = 28.692$ \AA{} and relaxed only the internal atomic positions
starting from those of Ba$_2$NiTeO$_6$~\cite{koeh72}.  After the
structural relaxations, the largest force components were
$8.30\times10^{-6}$ Ry/bohr for \bvo and $9.33\times10^{-5}$ Ry/bohr
for \bzto.  The lattice vectors were held fixed in the subsequent
calculations.

Density functional perturbation theory calculations at the Brillouin
zone centers were used to obtain dynamical matrices and Born effective
charges~\cite{baro01}. The self-consistency threshold of
$\verb|tr2_ph| = 10^{-14}$ was used for both compounds, and charge
neutrality and the acoustic sum rule were enforced.  The eigenvectors
of the mass-weighted dynamical matrix were unit normalized so that the
phonon coordinate $Q_m$ is in units of \AA$\sqrt{\textrm{amu}}$ and
the displacement of the atom $\kappa$ is given by
\[
\mathbf u_\kappa=\sum_m\frac{Q_m\mathbf e_{\kappa
    m}}{\sqrt{M_\kappa}}.
\]
{\sc phonopy} version 4.4.0 was used for diagonalizing the dynamical
matrix and generating the displacements for
\bzto~\cite{togo23a,togo23b}, while \verb|dynmat.x| and an internal
script were used for \bvo.  The projection of the atomic Born
effective charge tensors onto the phonon eigenvectors was done
using~\cite{sube17}
\[
\mathbf Z_m=\sum_\kappa
\frac{\mathbf Z_\kappa^*\mathbf e_{\kappa m}}{\sqrt{M_\kappa}}.
\]
Structures with displacements along the selected eigenvectors were
generated to calculate the energy surfaces as a function of the phonon
coordinates.  All remaining phonon coordinates were held fixed. The
sampling ranges are $|\eta| \leq 4$~\AA$\sqrt{\textrm{amu}}$ in \bvo,
$\rho \leq 4$~\AA$\sqrt{\textrm{amu}}$ in \bzto, and
$\sqrt{\qx^2+\qy^2} \leq 1$~\AA$\sqrt{\textrm{amu}}$ in both
compounds.  The ferroelastic modes have calculated frequencies of
91.62 cm$^{-1}$ in \bvo and 66.34$i$ cm$^{-1}$ in \bzto. The highest
$E_u$ transverse optical frequencies are 701.83 cm$^{-1}$ in \bvo and
635.89 cm$^{-1}$ in \bzto.

AI agents were used to develop computational scripts, perform density
functional and dynamics calculations, and analyze the results as
discussed in the AI Use Disclosure.

\section{Polynomial fits to the energy surfaces}
\label{app:fits}

The energy surfaces obtained from density functional calculations were
fitted with polynomials invariant under the respective point groups
using the linear least-squares method.  The energies were given equal
weights in the fitting.  For \bvo, the fit used a single polynomial in
$(\eta,\qx,\qy)$ containing symmetry-allowed terms up to sixth order
and energies from 512 structures.  For \bzto, the following three
contributions were fit separately.  The fits for pure $E_g$, pure
$E_u$, and interaction terms used up to tenth, sixth, and tenth
orders, and 238, 14, and 916 structures, respectively.  The
interaction energies were obtained by subtracting the individual mode
energies from the combined energy, all relative to the energy of the
parent structure.  For the calculations of the dynamics, the quadratic
coefficient of $\eta^2$ obtained from the fit was modified from
$15.08785$ to $-2.13819$ meV/U$^2$ per primitive cell in \bvo and the
coefficient of $\rho^2$ from $-10.04272$ to $-0.10$ meV/U$^2$ per
primitive cell in \bzto.  All other coefficients were kept unchanged.
The coefficients obtained from the fit and those used in the
calculations of dynamics are given in separate columns in a
machine-readable CSV file in the Supplemental
Material~\cite{supplemental}.  They use the convention
\[
V(\mathbf{x})=\sum_{\mathbf n}c_{\mathbf n}
\prod_j x_j^{n_j}.
\]
Here, $\mathbf{x}=(\eta,\qx,\qy)$ for \bvo and
$\mathbf{x}=(\eta_1,\eta_2,\qx,\qy)$ for \bzto.  Each row in the file
gives the coordinate powers $\mathbf{n}$ of the term and
corresponding coefficients.

The accuracy of the fit was determined by comparing the fitted and
density functional total energies for structures excluded from the
fits and displaced along both the ferroelastic and infrared modes.
The comparison was made before modifying the quadratic coefficients.
The \bvo comparison used 32 test structures and had root-mean-square
and maximum absolute errors of 0.00594 and 0.0121 meV per primitive
cell.  The \bzto comparison used 854 test structures and had
root-mean-square and maximum absolute errors of 0.000863 and 0.00336
meV per primitive cell.

The temperature corresponding to the value $a = -0.10$~meV/U$^2$ of
the coefficient of the $\rho^2$ term was estimated using a simplified
Landau model.  While making the estimate, I assumed that only this
coefficient varies with temperature and kept all the higher-order
coefficients obtained from the fit unchanged.  I assumed that $a$ has
a linear temperature dependence
\[
a(T) = a_{\mathrm{coex}} + \alpha(T - T_c).
\]
Here, $a_{\mathrm{coex}}$ corresponds to the value of the quadratic
coefficient at the transition temperature $T_c$ and $\alpha = da/dT$.
The measured temperature dependence of the squared angular frequency
of the parent-phase $E_g$ mode~\cite{more18,bado22} gives $\alpha
\approx 0.010$ meV/(U$^2$~K) per primitive cell.  The parent and
ferroelastic phases have equal free energies at a first-order
transition, and imposing this condition gives $a_{\mathrm{coex}} =
0.312$~meV/U$^2$ per primitive cell. Using $a=-0.10$ meV/U$^2$ per
primitive cell gives $T_c -T \simeq 40$~K.

\bibliography{ferroelastic-switching-paper}

\end{document}